\documentclass[pdflatex,sn-nature]{sn-jnl}

\usepackage{graphicx}%
\usepackage{multirow}%
\usepackage{amsmath,amssymb,amsfonts}%
\usepackage{amsthm}%
\usepackage{mathrsfs}%
\usepackage[title]{appendix}%
\usepackage{xcolor}%
\usepackage{textcomp}%
\usepackage{manyfoot}%
\usepackage{booktabs}%
\usepackage{algorithm}%
\usepackage{algorithmicx}%
\usepackage{algpseudocode}%
\usepackage{listings}%
\usepackage{geometry}
\theoremstyle{thmstyleone}%
\theoremstyle{thmstyletwo}%

\theoremstyle{thmstylethree}%

\begin{document}
\title[Article Title]{Percolation and Hidden Structural Transitions in Amorphous Silicon}


\author[1]{\fnm{Xu} \sur{Zhibin}}\email{xzb@ust.hk}
\author[1]{\fnm{Li} \sur{Mengmeng}}\email{mmli@ust.hk}
\author[2]{\fnm{Wang} \sur{Xipeng}}\email{xpwang@sdnu.edu.cn}
\author[3]{\fnm{Zhang} \sur{Huijun}}\email{huijun@xjtu.edu.cn}
\author*[1]{\fnm{Han} \sur{Yilong}}\email{yilong@ust.hk}
\affil[1]{\orgdiv{Department of Physics}, \orgname{The Hong Kong University of Science and Technology}, \orgaddress{\street{Clear Water Bay}, \city{Hong Kong SAR}, \country{China}}}

\affil[2]{\orgdiv{Shandong Provincial Key Laboratory of Light Field Manipulation Physics and Applications \& School of Physics and Electronics}, \orgname{Shandong Normal University}, \orgaddress{\city{Jinan}, \state{Shandong}, \country{China}}}

\affil[3]{\orgdiv{State Key Laboratory for Mechanical Behavior of Materials, School of Materials Science and Engineering}, \orgname{Xi'an Jiaotong University}, \orgaddress{\city{Xi’an}, \state{Shaanxi}, \country{China}}}

\abstract{
The microscopic nature of polyamorphic transitions in tetrahedral network glasses remains a fundamental challenge, partly due to difficulties in identifying a proper order parameter. We find that the fraction of distorted tetrahedral motifs provides a natural order parameter. Using high-fidelity machine-learning interatomic potentials, we show that the transition between low-density and high-density amorphous silicon near 10 GPa is governed by a percolation transition satisfying both the scaling and hyperscaling relations of the 3D random percolation universality class. We further uncover a hidden crossover near 6.5 GPa that divides the low-density glass into two subregions. Above this pressure, the proliferation of bond-bending and rocking motions triggers anomalous properties:  negative thermal expansion, a peak in tension--compression asymmetry, and elastic softening. Because these local motifs are tetrahedral rather than silicon-specific, this motif-based percolation framework should apply to other tetrahedral glasses.}

\maketitle

\section{Introduction} 
Amorphous solids are ubiquitous in nature and industry\cite{zallen2008physics}. A key research frontier is polyamorphism, the existence of distinct amorphous states of the same substance\cite{hedler2004amorphous,angell2008insights,anisimov2018thermodynamics,tanaka2020liquid}. This phenomenon has been observed in diverse systems, from elemental glasses\cite{poole1997polymorphic,deb2001pressure,hedler2004amorphous,mcmillan2005density,katayama2000first} and oxides\cite{mishima1985apparently,lee2009structure,hasmy2021percolation} to metallic alloys\cite{sheng2007polyamorphism,li2012electronic,cao2024continuous}.

However, the microscopic mechanism of polyamorphic transformations remains debated, with particular uncertainty over how local structural rearrangements develop into a macroscopic amorphous--amorphous transformation\cite{machon2014pressure,tanaka2020liquid,fan2024microscopic}. A central challenge is to identify the relevant local structural order parameter and determine how these local motifs organize collectively to produce the macroscopic transition.

Tetrahedral network-forming glasses, such as silicon (Si), silica (SiO$_2$), germanium, water, and GaAs, are important polyamorphic materials. Among them, amorphous silicon (a-Si) is an ideal model system because it is structurally simple and technologically important\cite{Street_1991}. With increasing pressure, a-Si exhibits a low-density amorphous--high-density amorphous (LDA--HDA) transition near $P=10~{\rm GPa}$, followed by pressure-induced crystallization\cite{deb2001pressure,deringer2021origins,fan2024microscopic}. Direct experimental access to the accompanying local structural changes is limited because they are difficult to resolve {\it in situ}. Complementary simulations are therefore essential, yet many conventional interatomic potentials fail to reproduce the pressure-induced phase behavior of a-Si\cite{wooten1985computer,bartok2018machine}.

The recently developed highly accurate machine-learned (ML) potential successfully reproduces the experimentally observed pressure-induced polyamorphism of a-Si\cite{bartok2018machine}, enabling reliable simulations of pressure-driven structural transformations\cite{deringer2021origins,fan2024microscopic,rosset2025signatures}. Recent simulations using this potential under rapid compression revealed complex LDA--HDA transformation pathways\cite{deringer2021origins,fan2024microscopic}. However, a quantitative structural framework linking local rearrangements to the macroscopic transformation is still lacking. Here, using a-Si as a model tetrahedral network glass, we show that the LDA--HDA transformation near 10 GPa coincides with a percolation transition of tetrahedrally disordered atoms, with critical behavior consistent with the standard 3D percolation universality class. We further identify a crossover near 6.5 GPa that separates the LDA into two regimes with distinct thermal and mechanical responses. Simulation details and definitions of the measured quantities are provided in the Supplementary Information.

\section{LDA--HDA transformation}

\begin{figure}[h!]
\centering
\includegraphics[width=0.55\textwidth]{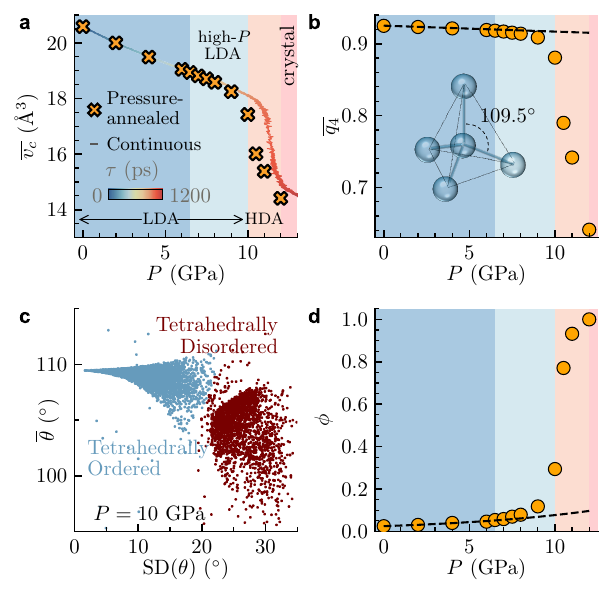}
\caption{\textbf{Polyamorphic structures of a-Si under different pressures.} \textbf{a} Average per-atom volume of a-Si in annealed states (crosses) and during continuous compression (curve colored by time). \textbf{b} Average tetrahedral order parameter $\overline{q_{\rm 4}}(P)$ follows a linear fit (dashed line) at $P<6.5$~GPa and decreases rapidly near the LDA--HDA transformation at $10$~GPa. Inset: a regular tetrahedron with $q_{\rm 4}=1$. \textbf{c} Distribution of atoms according to the mean bond angle $\bar{\theta}$ and the corresponding standard deviation SD$(\theta)$ at $P=10$~GPa. Atoms are classified as tetrahedrally ordered (blue) or tetrahedrally disordered (red). \textbf{d} Fraction $\phi$ of tetrahedrally disordered atoms. $\phi$ follows a linear fit (dashed line) at $P<6.5$~GPa and increases rapidly near the LDA--HDA transformation at $10$~GPa.}\label{fig1}
\end{figure}

The inverse local density of an atom is characterized by the volume of its Voronoi cell. Fig.~\ref{fig1}a shows that the mean cell volume per atom $\overline{v_c}$ decreases continuously with hydrostatic pressure during continuous compression\cite{deringer2021origins,cao2024continuous}. To reduce protocol-dependent effects associated with continuous compression, we additionally analyze independently well-annealed states (stationary in structures and energetics, see Supplementary Fig.~S2) prepared at each target pressure (Fig.~\ref{fig1}a and Supplementary Fig.~S1). In these states, $\overline{v_c}$ changes most rapidly near $10~{\rm GPa}$, corresponding to the LDA--HDA transformation. At $12~{\rm GPa}$, the sample crystallizes (Supplementary Fig.~S4). The coordination-number distributions show a transformation from predominantly four-fold at low pressure toward mainly sixfold near the LDA--HDA transformation, followed by predominantly eightfold upon crystallization (Supplementary Fig.~S5).

At low pressure, crystalline and amorphous Si are dominated by four-fold tetrahedral coordination\cite{kittel2018introduction}. The local tetrahedral geometry is commonly characterized by the tetrahedral order parameter $q_{\rm 4}$ (Eq.~\ref{eq4})\cite{errington2001relationship}. $q_{\rm 4}\approx 1$ constrains the bond angles around the central atom but does not fix the relative orientation of neighboring tetrahedra. Thus, an averaged $\overline{q}_{\rm 4}\approx 1$ does not imply crystalline periodicity, even at the nanoscale, as commonly occurs in tetrahedral network glasses. As shown in Fig.~\ref{fig1}b, $\overline{q_{\rm 4}}(P)$ averaged over all atoms decreases approximately linearly at $P<6.5~{\rm GPa}$, indicating gradual distortion of the local tetrahedral motifs. Near $P\simeq10~{\rm GPa}$, $\overline{q_{\rm 4}}$ decreases most rapidly, indicating a pronounced loss of local tetrahedral order across the LDA--HDA transformation.

For a regular tetrahedral environment, the Si bond angle is $\theta=109.5^\circ$ (Fig.~\ref{fig1}b) and deviates from this value under thermal fluctuations and structural distortion. The mean bond angle $\bar{\theta}$ (Eq.~\ref{eq7}) and its standard deviation SD$(\theta)$ (Eq.~\ref{eq8}) have been used as effective measures of local structure in a-Si\cite{demkowicz2004high}. In the $\bar{\theta}$--SD$(\theta)$ parameter space, Si atoms separate into two distinct groups\cite{demkowicz2004high}, as shown in Fig.~\ref{fig1}c, providing a natural criterion for distinguishing tetrahedrally ordered atoms ($\bar{\theta}\simeq109.5^\circ$ with a small variance) from tetrahedrally disordered atoms with larger angular distortions\cite{fan2017correlating,ding2024anomalous}. The two-parameter $\bar{\theta}$--SD$(\theta)$ characterization separates the mean bond angle from its spread, whereas $\overline{q_{\rm 4}}$ mixes both into a single scalar. This bimodal separation in Fig.~\ref{fig1}c persists across the studied pressure range (Supplementary Fig.~S7). As shown in Fig.~\ref{fig1}d, the fraction of disordered atoms, $\phi(P)$, increases linearly at $P < 6.5~{\rm GPa}$ and exhibits the maximum slope at $P \approx 10~{\rm GPa}$, corresponding to the LDA-HDA transition.

\section{Percolation transition} 

\begin{figure}[h!]
\centering
\includegraphics[width=\textwidth]{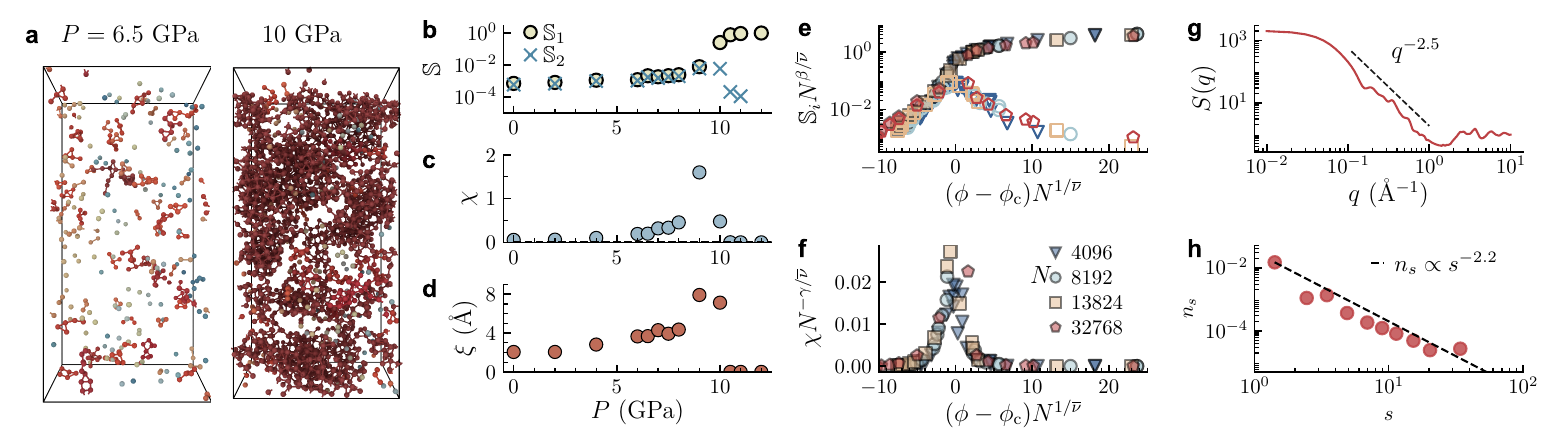}
\caption{\textbf{Percolation at the LDA-HDA transition.} \textbf{a} Clusters of tetrahedrally disordered atoms at $6.5~{\rm GPa}$ and $10~{\rm GPa}$. Ordered atoms are hidden for clarity. Neighboring clusters are distinguished by different colors. \textbf{b} Relative size of the largest and second-largest clusters, $\mathbb{S}_1$ and $\mathbb{S}_2$. \textbf{c} Susceptibility $\chi$. \textbf{d} Correlation length $\xi$ of the clusters of tetrahedrally disordered atoms. \textbf{e,f} Finite-size scaling of the clusters of tetrahedrally disordered atoms with fitted parameters $(\phi_{\rm c},\overline{\nu},\beta,\gamma)=(0.23,2.64,0.40,1.71)$. \textbf{g} Structure factor $S(q)$ (Eq.~\ref{eq11}) of the largest cluster of tetrahedrally disordered atoms at $10\rm~GPa$. \textbf{h} Cluster size distribution $n_s$ follows $n_s\sim s^{-\tau}$ at $10\rm~GPa$. }\label{fig2}
\end{figure}

Because the fraction $\phi(P)$ increases from 0 to 1 (Fig.~\ref{fig1}d), the largest cluster must percolate above some threshold pressure $P_c$ (Fig.~\ref{fig2}a). The central non-trivial question is whether this geometric connectivity undergoes a critical percolation transition governed by universal scaling. To address this, continuous-compression trajectories verify that this connectivity develops smoothly. As pressure increases, $S_1$ grows progressively while $S_2$ and $\chi$ peak smoothly (Supplementary Fig.~S8), thereby ruling out an apparent discontinuity caused by the discrete pressure sampling of the pressure-annealed states. Importantly, the connectivity is not a simple random filling. At any $\phi$, the disordered motifs form much larger clusters than they would in a random control (Supplementary Fig.~S10a). This behavior demonstrates a nonrandom microscopic organization driven by short-ranged spatial correlations that decay within a few atomic spacings (Supplementary Fig.~S10b). Signatures of a percolation transition in a finite system include the maximum growth rate of the largest cluster, peaks in the second-largest cluster size, susceptibility $\chi=N\sum_{i\neq 1}{\mathbb{S}_i}^2$\cite{stauffer2018introduction} and the correlation length $\xi$ (Eq.~\ref{eq10}) (i.e., the weighted average radius of gyration of the finite clusters)\cite{stauffer2018introduction}. As confirmed in Fig.~\ref{fig2}b--d, $\mathbb{S}_1$ grows most rapidly while $\mathbb{S}_2$, $\chi$, and $\xi$ peak at $10~{\rm GPa}$, coinciding with the LDA–HDA transition. The slight deviation is likely a finite-size effect. To establish the critical nature of this transition, we perform finite-size scaling analysis and verify the hyperscaling relations\cite{stauffer2018introduction}:
\begin{equation}\label{eq1}
d\nu=2\beta+\gamma,
\end{equation}
\begin{equation}\label{eq2}
D_{\rm f}=d-\beta/\nu,
\end{equation}
\begin{equation}\label{eq3}
\tau=2+\beta/(\beta+\gamma)=1+d/D_{\rm f},
\end{equation}
where $d=3$ is the space dimension; $D_{\rm f}$ is the fractal dimension of clusters; $\beta$, $\nu$, and $\gamma$ are measured by finite-size scaling\cite{privman1990finite}: for a system with $N$ atoms, the $i$-th cluster size $\tilde{\mathbb{S}_i}\sim N^{-\beta/\overline{\nu}}\tilde{\mathbb{S}_{i}}((\phi-\phi_{\rm c})N^{1/\overline{\nu}})$ and susceptibility $\chi\sim N^{\gamma/\overline{\nu}}\tilde{\chi}((\phi-\phi_{\rm c})N^{1/\overline{\nu}})$, where $\overline{\nu}\equiv d\nu$. The scaling function $\tilde{\mathbb{S}}_{i}$ and $\tilde{\chi}$ are independent of $N$. The threshold of $\phi_{\rm c}=0.23$ is determined by the peak positions of $\mathbb{S}_2(\phi)$ and $\chi(\phi)$ shown in Supplementary Fig.~S9.

With fitted critical exponents $\overline{\nu}=2.64$, $\beta=0.40$, and $\gamma=1.71$, all the curves in Fig.~\ref{fig2}e,f are well collapsed. These exponents are close to the values of $\nu^*=0.875$, $\beta^*=0.418$, and $\gamma^*=1.79$ in standard 3D percolation\cite{fisher1972scaling,stauffer2018introduction}.

In percolation theory, large clusters at $\phi_{\rm c}$ are fractals with the structure factor $S(q)\sim q^{-D_f}$ and this scaling approximately holds near $\phi_{\rm c}$. As shown in Fig.~\ref{fig2}g, $D_f=2.5$, which agrees with the theoretical ${D_f}^*=2.53$ for 3D standard percolation\cite{stauffer2018introduction,isichenko1992percolation} and satisfies Eq.~\ref{eq2}. The cluster-size distribution follows $n_s\sim s^{-\tau}$ with a fitted exponent $\tau\simeq2.2$. The fitted exponents from Fig.~\ref{fig2}e--h verify Eqs.~\ref{eq1}--\ref{eq3} and agree with the standard 3D percolation universality class. This macroscopically random universality does not contradict the microscopic nonrandom organization (Supplementary Fig.~S10). Because the spatial correlations among the distorted motifs are short-ranged, their local geometrical details are washed out at large scales, allowing the system to converge into the standard 3D percolation behavior near the critical point. In addition, the distributions of Voronoi volumes and tetrahedral order parameters exhibit single peak across the LDA--HDA transformation (Supplementary Fig.~S6), consistent with the observations under rapid pressure changes~\cite{fan2024microscopic}. These results support a continuous structural transformation rather than a nucleation-and-growth first-order transition.

\section{Two subregions in LDA}

\begin{figure}[h!]
\centering
\includegraphics[width=0.55\textwidth]{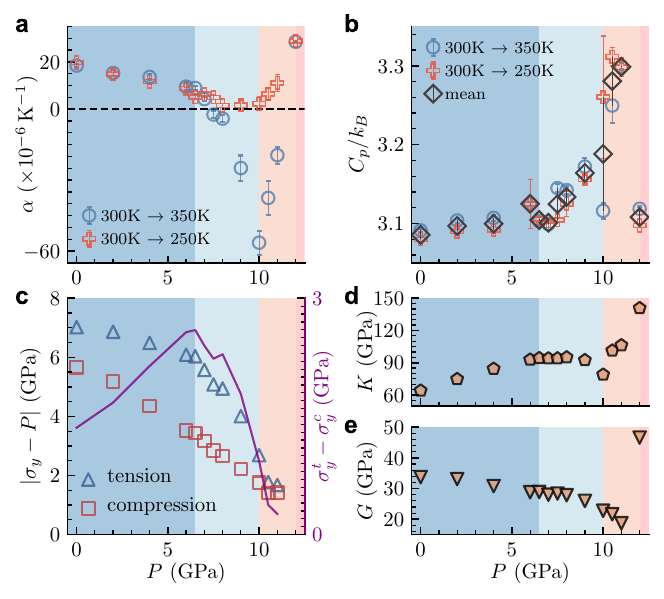}
\caption{\textbf{Thermal and mechanical responses reveal two subregions within LDA.} \textbf{a} Thermal expansion coefficient $\alpha(P)$ obtained from the temperature intervals $300\rightarrow350$~K and $300\rightarrow250$~K. The two responses remain similar at low pressure but separate markedly in the high-pressure LDA regime, where the higher-temperature response becomes negative. \textbf{b} Heat capacity $C_p(P)$ obtained over the two temperature intervals, with diamonds denote their mean to highlight the pressure trend\cite{zink2006thermal}. \textbf{c} Yield strengths with hydrostatic pressure removed, $|\sigma_{\rm y}-P|$, under tension (circles) and compression (squares). Their difference, $\sigma_{y}^{t}-\sigma_{y}^{c}$ (curve), quantifies the tension--compression asymmetry and exhibits a peak near 6.5~GPa. \textbf{d} Bulk modulus $K(P)$, i.e., inverse compressibility. \textbf{e} Shear modulus $G(P)$.}\label{fig3}
\end{figure}

Besides revealing a percolation transition at the LDA-HDA boundary (Fig.~\ref{fig2}), we discover two subregions in LDA with distinct thermal and mechanical properties (Fig.~\ref{fig3}). A distinct crossover near $6.5~\mathrm{GPa}$ has not been reported experimentally in a-Si. Our simulations predict this crossover and its accompanying signatures in transverse vibrations, thermal expansion, and mechanical softening. As shown in Fig.~\ref{fig3}a, the thermal expansion coefficient $\alpha(P)$ shows markedly different pressure dependences above $\sim6.5~{\rm GPa}$. Because $\alpha$ in glasses is intrinsically temperature dependent owing to anharmonic and configurational features\cite{fabian1997thermal}, the slopes sampled over $250$--$300$~K and $300$--$350$~K need not coincide. In particular, $\alpha$ obtained over $300$--$350$~K becomes negative above $7.5~{\rm GPa}$. Such anomalous negative thermal expansion has been reported in crystalline systems but is rarely observed in amorphous solids near room temperature\cite{dove2016negative}. The magnitude of the negative thermal-expansion response is largest near the LDA--HDA transition at $10~{\rm GPa}$ and becomes positive after crystallization at $12~{\rm GPa}$. As shown in Fig.~\ref{fig3}b, the constant-pressure heat capacity $C_p(P)$ exhibits a corresponding crossover: it varies only weakly with pressure below $\sim6.5~{\rm GPa}$ and increases more rapidly in the high-pressure LDA regime. $C_p(P)$ reaches a maximum near $11~{\rm GPa}$, immediately before crystallization at $12~{\rm GPa}$ (Figs.~S4 and S5), and then decreases sharply upon crystallization.

The yield stress $\sigma_{\rm y}$ in Fig.~\ref{fig3}c is measured from the peak of the stress–strain curve under tension and compression (Supplementary Fig.~S14). Their difference quantifies the tension--compression asymmetry (TCA), which peaks at $6.5~{\rm GPa}$, the boundary between the two LDA subregions, and nearly vanishes in HDA ($10$--$12~{\rm GPa}$). TCA of the yield stress is important in constitutive modeling (e.g., of stress-strain response) and failure prediction\cite{schuh2007mechanical,schuh2003atomistic}. In contrast to most materials, where the tensile strength is lower than the compressive strength, a recent simulation discovered the opposite TCA in a-Si at atmospheric pressure ($\sim 10^{-4}$~GPa)\cite{wang2021tension}, which is critical for microelectronic devices. Here, we reveal the pressure evolution of this unusual TCA over a much broader pressure range (Fig.~\ref{fig3}c).

Whereas amorphous solids typically stiffen under pressure\cite{dove1993introduction}, both the bulk modulus $K$ and shear modulus $G$ exhibit anomalous pressure-induced softening in our system (Fig.~\ref{fig3}d,e). In particular, $K(P)$ reaches a maximum at $6.5~{\rm GPa}$ and decreases throughout the high-pressure LDA regime, providing an additional mechanical signature of the crossover between the two LDA subregions.

\section{Vibrational response}

\begin{figure}[h!]
\centering
\includegraphics[width=\textwidth]{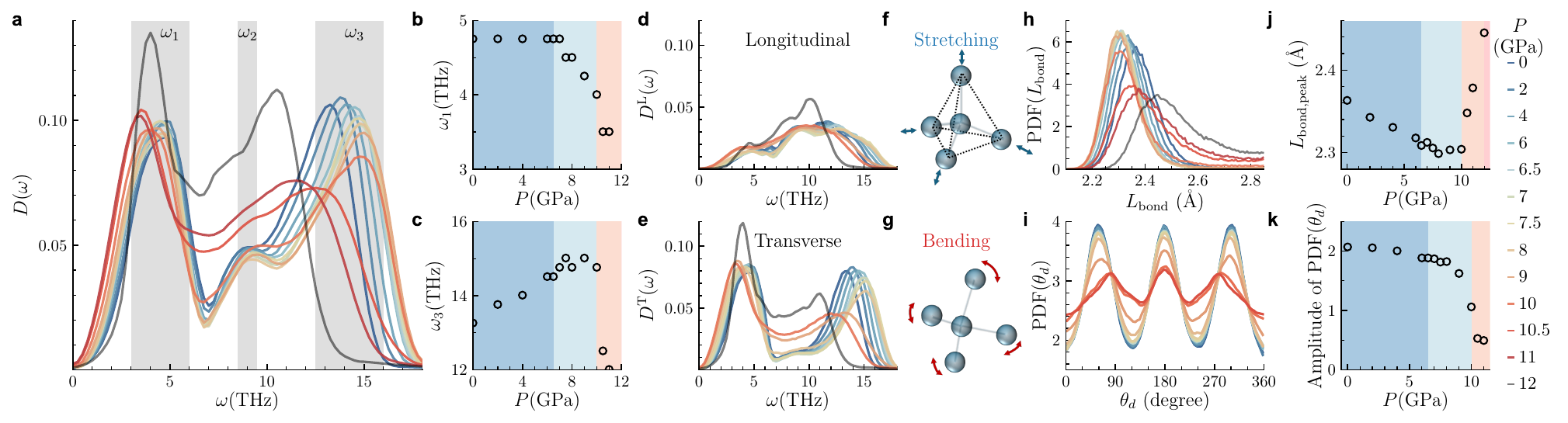}
\caption{\textbf{The vibrational density of states.} \textbf{a} The total VDOS $D(\omega)$ (Eq.~\ref{eq14}) peaks at $(\omega_1,\omega_2,\omega_3)$ in the three gray regions. \textbf{b,c} First and third peak positions $\omega_{\rm 1}$ and $\omega_{\rm 3}$ in \textbf{a}. \textbf{d,e} Longitudinal and transverse components of $D(\omega)$ (Eqs.~\ref{eq18} and \ref{eq19}); \textbf{f,g} atomic vibrations for the longitudinal (\textbf{f}) and transverse (\textbf{g}) modes, respectively. \textbf{h} Bond length distribution. \textbf{i} Dihedral angle distribution between all neighboring tetrahedra. \textbf{j} Peak position of the bond length distribution in \textbf{h}. \textbf{k} Mean peak-to-peak amplitude of PDF$(\theta_{d})$ in \textbf{i}.}\label{fig4}
\end{figure}

To probe the microscopic vibrational signatures associated with the anomalous thermal and mechanical properties in the $[6.5,10]$~GPa subregion, we analyze the vibrational density of states (VDOS) as a function of $P$ (Fig.~\ref{fig4}a). The VDOS exhibits three broad features\cite{smith1971raman} centered at $(\omega_1,\omega_2,\omega_3)\simeq(5,10,15)$~THz. The low-frequency feature at $\omega_1$ lies in the frequency range where excess low-frequency vibrational modes are commonly observed in glasses\cite{shintani2008universal,lerner2021quasilocalized}. For $P<6.5$~GPa, $\omega_1$ remains nearly constant and then decreases with increasing pressure for $P>6.5$~GPa (Fig.~\ref{fig4}b). The intermediate-frequency peak at $\omega_2$ contains contributions from both acoustic-like and optical-like vibrations\cite{marinov1997model}, and its position changes little for $P<10~{\rm GPa}$. In contrast, the high-frequency peak at $\omega_3$ shows a pronounced pressure dependence (Fig.~\ref{fig4}c): $\omega_3(P)$ increases for $P<6.5$~GPa, exhibits a plateau for $6.5<P<10$~GPa, and decreases sharply for $P>10~{\rm GPa}$.

We further decompose the VDOS into longitudinal and transverse components. The longitudinal component is associated primarily with bond stretching, whereas the transverse component is associated with softer bond-bending and rocking motions\cite{beltukov2016boson}. As shown in Fig.~\ref{fig4}d, the longitudinal VDOS changes only weakly for $P<11~{\rm GPa}$, indicating that the bond stretching is insensitive to pressure in the amorphous phases. In contrast, the transverse VDOS (Fig.~\ref{fig4}e) exhibits a pressure dependence similar to that of the total VDOS, revealing that the pressure-induced frequency shifts are dominated by changes in the transverse component.

Bond stretching and bending reflect the local structural changes, which can be described by variations in bond lengths and angular configurations, respectively. The bond-length distribution exhibits a peak in Fig.~\ref{fig4}h. As pressure increases, the peak position decreases for $P < 6.5~{\rm GPa}$, saturates for $6.5<P < 10~{\rm GPa}$, and increases for $P>10$~GPa (Fig.~\ref{fig4}j), signalling progressive bond compression at low $P$ and bond-length saturation in the high-pressure LDA regime, followed by bond-length reorganization across the LDA--HDA transformation. The relative orientation of neighboring tetrahedra is characterized by the dihedral angle $\theta_d$ (Eq.~\ref{eq5})\cite{wooten1985computer}. As shown in Fig.~\ref{fig4}i, the distribution of dihedral angles between neighboring tetrahedra exhibits three peaks at approximately $60^\circ$, $180^\circ$, and $300^\circ$, reflecting the threefold torsional symmetry of the tetrahedral network. The peaks remain nearly unchanged for $P < 6.5~{\rm GPa}$, then broaden and decrease in height for $P > 6.5~{\rm GPa}$ (Fig.~\ref{fig4}i), indicating enhanced orientational distortion of neighboring tetrahedra. Combining the trends of bond lengths and dihedral angles, we conclude that the compression-induced structural changes are dominated by bond-length compression for $P<6.5~{\rm GPa}$, whereas the $6.5$--$10~{\rm GPa}$ regime is characterized by nearly saturated bond lengths and increasingly pronounced angular and orientational rearrangements.

The pressure-dependent variations in the VDOS, bond lengths, and angular structure (Fig.~\ref{fig4}) provide a microscopic picture consistent with the thermal and mechanical responses in Fig.~\ref{fig3}. For $P<6.5~{\rm GPa}$, the transverse vibrational spectrum and angular structure vary only weakly with pressure, while $C_p$ remains nearly constant. Above $6.5~{\rm GPa}$, the transverse spectrum softens and the orientational distribution broadens, coincident with the more rapid increase of $C_p$ (Figs.~\ref{fig4}e,i and \ref{fig3}b). Bond-bending, rocking and related transverse motions can contract a tetrahedral network\cite{fabian1997thermal}, providing a microscopic basis for the negative thermal expansion observed in the $6.5$--$10~{\rm GPa}$ regime (Fig.~\ref{fig3}a): transverse displacement of the middle Si atom in a three-atom chain can reduce the separation between the two end atoms and thereby contract the local structure. By contrast, the low-pressure LDA regime is dominated by standard anharmonic bond stretching under heating, and thus exhibits positive $\alpha$. At $P=10^{-4}$~GPa, compression-induced structural densification, involving transformation of some atoms from tetrahedral ($sp^3$) to higher-coordination metallic-like configurations, was shown to lower the activation energy for shear events under compression\cite{wang2021tension}. This mechanism explains the TCA observed in the low-pressure LDA regime. The maximum in TCA near $6.5~{\rm GPa}$ coincides with the crossover from bond-length compression to increasingly pronounced angular and orientational rearrangements, suggesting competition between these two deformation mechanisms. The softening of the bulk modulus $K$ (Fig.~\ref{fig3}d) and shear modulus $G$ (Fig.~\ref{fig3}e) over the $6.5$--$10~{\rm GPa}$ regime is consistent with enhanced angular flexibility. Such rearrangements can reduce the resistance of local structural units to both volumetric and shear deformation, thereby providing a microscopic route to the observed elastic softening.

\section{Discussion} 
A central challenge in glass physics is identifying a proper order parameter that can reveal the underlying nature of the amorphous transitions. For the liquid-to-glass transition, bond-orientational order, local symmetry, and configurational overlap have been used as structural order parameters to quantify the growth of ordering and its relation to dynamical arrest~\cite{leocmach2012roles,hu2015fivefold,lubchenko2007theory,berthier2011theoretical,tanaka2012bond}. For the glass-glass transition, however, conventional structural descriptors, such as $q_4$ for tetrahedral network glasses, have been limited to structural characterization. Percolation analysis, by contrast, requires assigning each atom to one of two states. Here, the bimodal separation in the \(\bar{\theta}\)--SD\((\theta)\) (Fig.~\ref{fig1}c) provides a natural threshold-free order parameter. Because the motifs are based on tetrahedral geometry rather than specific to silicon chemistry, this framework offers a viable route for investigating polyamorphism in other tetrahedral network glasses.

The percolation picture has previously been proposed for the liquid--glass transition, including the growth and connectivity of five-fold-symmetric structures, force-bearing networks, and mobile or immobile particle clusters (e.g., refs.~\cite{pastore2016cluster,dyre2026physics,hu2015fivefold,tong2020emergent,gao2025unified}) as well as the spatial network of coordinated polyhedrons in the SiO$_2$ glass-glass transitions~\cite{hasmy2021percolation}. In these contexts, percolation provides a natural spatial picture: when the population of certain local motifs increase from nearly zero to nearly 100\%, macroscopic spatial connectivity must inevitably occur at some intermediate stage. However, whether such connectivity constitutes a genuine critical percolation transition--exhibiting scale invariance,  finite-size scaling, and hyperscaling-- has rarely been tested in either the glass transition or polyamorphic glass--glass transitions. Through rigorous finite-size scaling and hyperscaling analyses of the order parameter, we demonstrate that the LDA--HDA transformation is a critical geometric percolation belonging to the 3D random percolation universality class (Fig.~\ref{fig2}). This critical percolation framework supports a continuous structural transformation rather than a macroscopic two-phase coexistence and nucleation-and-growth behavior. This interpretation is further supported by the single-peaked distributions of our structural parameters across the LDA--HDA transformation (Supplementary Fig.~S6 and ref.~\cite{fan2024microscopic}).

We also find that LDA contains two subregions separated near $6.5~{\rm GPa}$ by a structural and vibrational crossover. Although the macroscopic density shows no pronounced discontinuity at this pressure, several anomalous physical signatures emerge simultaneously, including a rapid increase in heat capacity, a temperature-dependent negative thermal expansion, a nonmonotonic TCA peaking near $6.5~{\rm GPa}$, and elastic softening (Fig.~\ref{fig3}). Analysis of the VDOS, bond lengths, and tetrahedral orientations reveals that the $6.5$--$10~{\rm GPa}$ regime is driven by an enhanced transverse vibrational response, nearly saturated bond lengths, and increasingly pronounced angular and orientational rearrangements (Fig.~\ref{fig4}). These microscopic changes provide the definitive structural and vibrational origin for the observed anomalous thermal and mechanical properties. Remarkably, the coexistence of these anomalies within a single amorphous state circumvents the structural instabilities associated with abrupt phase transitions, thereby providing promising new design possibilities for pressure-responsive materials. The predicted transverse-mode softening and negative thermal expansion could be directly examined in future experiments via high-pressure vibrational spectroscopy and thermal-expansion measurements.

\section*{Methods}

\subsection*{Molecular dynamics simulation}

To accurately model the complex, multibody interactions in a-Si, we employ a machine-learning interatomic potential (MLIP) based on the Gaussian Approximation Potential (GAP) framework\cite{bartok2018machine}. This approach achieves near-quantum accuracy. Following a protocol similar to those in refs.\cite{deringer2021origins,wang2021tension}, we generate stable a-Si sample using Large-scale Atomic/Molecular Massively Parallel Simulator (LAMMPS) as follows. A silicon crystal with diamond cubic structure consisting of 8192 atoms with periodic boundary conditions in all three directions is first heated from $300~{\rm K}$ to $2800~{\rm K}$ over $50~{\rm ps}$ and then relaxed at $2800~{\rm K}$ for another $50~{\rm ps}$ in an \textit{NPT} ensemble at $P=0$. The resulting liquid is cooled to $1500~{\rm K}$ over $100~{\rm ps}$ and equilibrated at this temperature for a further $100~{\rm ps}$. Subsequently, the liquid silicon is quenched to $300~{\rm K}$ over $2000~{\rm ps}$ at $P=0$ and finally relaxed at $300~{\rm K}$ for $200~{\rm ps}$ to obtain a stable a-Si.

As shown in Supplementary Fig.~S1, we hydrostatically compress this a-Si sample to different target pressures over $200~{\rm ps}$ and subsequently relax it at each target pressure for the specified duration. All material properties presented in Fig.~\ref{fig1}b--d and Figs.~\ref{fig2}--\ref{fig4} are measured from these pressure-annealed states. For the continuous compression shown in Fig.~\ref{fig1}a, the hydrostatic pressure is increased linearly from 0 to $13~{\rm GPa}$ over $1200~{\rm ps}$ at $300~{\rm K}$.

\subsection*{Structural analysis}

The tetrahedral order parameter for a silicon atom is defined as
\begin{equation}\label{eq4}
q_{4}=1-\frac{3}{8}\sum_{i=1}^{3}\sum_{j=i+1}^{4}\left(\cos \psi_{ij}+\frac{1}{3}\right)^{2},
\end{equation}
where the angle $\psi_{ij}$ is formed between the bonds from the central atom to its $i$- and $j$-th nearest neighbors\cite{chau1998new}.

The relative orientation of neighboring tetrahedra is characterized by the oriented dihedral angle $\theta_d$. For four bonded atoms $A$--$B$--$C$--$D$, we define
\begin{equation*}
\mathbf b_1=\mathbf r_A-\mathbf r_B,\qquad \mathbf b_2=\mathbf r_C-\mathbf r_B,\qquad \mathbf b_3=\mathbf r_D-\mathbf r_C,
\end{equation*}
and the unit normals
\begin{equation*}
\hat{\mathbf n}_1= \frac{\mathbf b_1\times\mathbf b_2}{|\mathbf b_1\times\mathbf b_2|}, \qquad \hat{\mathbf n}_2= \frac{\mathbf b_2\times\mathbf b_3}{|\mathbf b_2\times\mathbf b_3|}.
\end{equation*}

The oriented dihedral angle is then calculated as
\begin{equation}\label{eq5}
\theta_d= \operatorname{mod}_{2\pi} \left[ \operatorname{atan2} \left( (\hat{\mathbf n}_1\times\hat{\mathbf n}_2)\cdot\hat{\mathbf b}_2, \hat{\mathbf n}_1\cdot\hat{\mathbf n}_2 \right) \right],
\end{equation}
where $\hat{\mathbf b}_2=\mathbf b_2/|\mathbf b_2|$ and $0\le\theta_d<2\pi$.

The Si--Si bond-length distribution is defined as
\begin{equation}\label{eq6}
\mathrm{PDF}(L_{\rm bond})=\frac{\left\langle\sum_{i<j}\Theta(r_c-r_{ij})\delta(L_{\rm bond}-r_{ij})\right\rangle}{\left\langle\sum_{i<j}\Theta(r_c-r_{ij})\right\rangle},
\end{equation}
where $L_{\rm bond}$ is the Si--Si bond length and $r_c=2.85~\text{\AA}$ is the neighbor cutoff. The distribution in Fig.~\ref{fig4}h is normalized such that $\int \mathrm{PDF}(L_{\rm bond})\,dL_{\rm bond}=1$, and its peak position defines the characteristic bond length shown in Fig.~\ref{fig4}j.

We adopt the method described in ref.\cite{demkowicz2004high} to characterize the local angular environment. For each atom $i$, we calculate all bond angles within a cutoff of $r_c=2.85~\text{\AA}$. The mean bond angle $\overline{\theta}_i$ and the corresponding standard deviation $\mathrm{SD}(\theta_i)$ are defined as
\begin{equation}\label{eq7}
\overline{\theta}_i = \frac{1}{n_i} \sum_{j=1}^{n_i} \theta_{ij},
\end{equation}
\begin{equation}\label{eq8}
\mathrm{SD}(\theta_i) = \sqrt{\frac{1}{n_i}\sum_{j=1}^{n_i} \left(\theta_{ij}-\overline{\theta}_i\right)^2},
\end{equation}
where $\theta_{ij}$ denotes the $j$-th bond angle associated with atom $i$, and $n_i$ is the total number of such bond angles. As shown in Fig.~\ref{fig1}c and Supplementary Fig.~S7, the atoms separate into a tetrahedrally ordered branch near the ideal tetrahedral angle and a more distorted population in the $\overline{\theta}$--$\mathrm{SD}(\theta)$ plane. We distinguish these populations using a single pressure-independent linear boundary, $\overline{\theta}_i = 0.80\,\mathrm{SD}(\theta_i)+89.0^\circ$, which follows the valley separating the two populations over the studied pressure range. Atoms above this boundary are classified as tetrahedrally ordered, whereas those below it are classified as tetrahedrally disordered. The same criterion is applied to all pressures, system sizes, and configurations. Two tetrahedrally disordered atoms are considered connected when their separation is smaller than $r_c=2.85~\text{\AA}$. The resulting percolation threshold is robust against reasonable variations of the connectivity cutoff (Supplementary Fig.~S3).

\subsection*{Characteristics of the percolation transition}

The relative size of a cluster of disordered atoms is given by $\mathbb{S}_i=s_i/N$, where $s_i$ is the number of atoms in the $i$-th largest cluster\cite{stauffer2018introduction}. The radius of gyration for a cluster of size $s$ is calculated as
\begin{equation}\label{eq9}
R_{g,s} = \left( \frac{1}{2s^{2}} \sum_{i,j} r_{ij}^{2} \right)^{1/2},
\end{equation}
where the sum runs over all pairs of atoms in the cluster\cite{stauffer2018introduction}. The correlation length is then obtained from
\begin{equation}\label{eq10}
{\xi }^{2}=\frac{{\sum}_{s}2{R}_{g,s}^{2}{s}^{2}{n}_{s}}{{\sum }_{s}{s}^{2}{n}_{s}},
\end{equation}
where $n_s$ is the number of clusters of size $s$ and the largest cluster is excluded from the sums\cite{stauffer2018introduction}.

The structure factor of a cluster containing $N_c$ atoms is computed using the Debye isotropic scattering formula:
\begin{equation}\label{eq11}
S(q)=1+\frac{1}{N_c} \sum_{i=1}^{N_c}\sum_{j\neq i}^{N_c} \frac{\sin(qr_{ij})}{qr_{ij}},
\end{equation}
For Fig.~\ref{fig2}g, $N_c$ corresponds to the number of atoms in the largest cluster.

\subsection*{Thermal properties}

The annealed samples at $300~{\rm K}$ are independently heated to $350~{\rm K}$ and cooled to $250~{\rm K}$ over $200~{\rm ps}$, respectively. Thermal properties are estimated from the slopes of $H(T)$ and $V(T)$ over the $300$--$350~{\rm K}$ and $250$--$300~{\rm K}$ intervals (Supplementary Fig.~S12). The constant-pressure heat capacity per atom is obtained from
\begin{equation}\label{eq12}
C_p=\frac{1}{N}\left(\frac{\partial H}{\partial T}\right)_P,
\end{equation}
where $H=E_{\rm total}+PV$ and $N$ is the number of atoms. The volumetric thermal expansion coefficient is obtained from
\begin{equation}\label{eq13}
\alpha=\frac{1}{V}\left(\frac{\partial V}{\partial T}\right)_P.
\end{equation}

\subsection*{Mechanical properties}

The yield strength with hydrostatic pressure removed $\sigma_{\rm y}$ is determined from uniaxial tensile and compressive deformation tests. Simulations are performed under constant pressure in the $x$ and $y$ directions, while a constant strain rate $\dot{\varepsilon}=5\times10^{9}{\rm s}^{-1}$ is applied along the $z$ direction to impose tension or compression. The total strain for all tests is 16\%, exceeding the yielding strain of all samples. The corresponding stress-strain curves are shown in Supplementary Fig.~S14. The yield strength is taken as the maximum stress (ultimate tensile strength) on each stress-strain curve. The elastic stiffness tensor $C_{ij}$ is obtained using small-strain deformations\cite{clavier2017computation}. The bulk and shear moduli are then calculated as $K=\frac{C_{11}+2C_{12}}{3}$, $G=\frac{C_{44}}{2}+\frac{C_{11}-C_{12}}{4}$.

\subsection*{VDOS}

We calculate the VDOS from atomic velocity trajectories using the velocity power spectrum, which is equivalent to the Fourier transform of the velocity autocorrelation function\cite{allen2017computer}. For a-Si in the pressure-annealed states at different pressures, we analyze a trajectory comprising 1000 consecutive frames sampled at intervals of $4\times10^{-3}~{\rm ps}$.

The total VDOS is then obtained by normalizing the sum of the squared frequency-domain velocities:
\begin{equation}\label{eq14}
D(\omega) = \frac{1}{N} \sum_{i=1}^N |\tilde{\mathbf{v}}_i(\omega)|^2,
\end{equation}
where $\tilde{\mathbf{v}}_i(\omega) = \mathcal{F}[\mathbf{v}_i(t)]$ is the Fourier transform of $\mathbf{v}_i(t)$.

To decompose the VDOS into longitudinal and transverse components, we construct the Voronoi projection matrix $A$ from the final configuration. Each element of this $N\times 3N$ matrix represents the relative change of the volume $V_i$ of the $i$-th Voronoi cell with respect to the displacement $R_{j\beta}$ of the $j$-th atom along the $\beta$ direction\cite{beltukov2016boson}:
\begin{equation}\label{eq15}
{A}_{i,j\beta}=\frac{1}{V_i}\frac{\partial V_i}{\partial R_{j\beta}}.
\end{equation}

By definition, the transverse component $u_T$ of a displacement vector $u$ satisfies $Au_T=0$. The orthogonal longitudinal component $u_L$ is then obtained via projection:
\begin{equation}\label{eq16}
u_L =A^T(AA^T)^{-1}Au,~ u_T =u-A^T(AA^T)^{-1}Au.
\end{equation}

The frequency-dependent fractions of the longitudinal and transverse components are given by:
\begin{equation}\label{eq17}
f_L(\omega) = \frac{u_L^\dagger u_L}{u^\dagger u},\qquad f_T(\omega) = 1 - f_L(\omega),
\end{equation}
where $^\dagger$ denotes the conjugate transpose. Finally, the decomposed VDOS spectra are given by\cite{beltukov2016boson}:
\begin{equation}\label{eq18}
D_L(\omega) = D(\omega) \cdot f_L(\omega),
\end{equation}
\begin{equation}\label{eq19}
D_T(\omega) = D(\omega) \cdot f_T(\omega).
\end{equation}

\subsection*{Results from an alternative potential}

Additionally, we repeat the simulations using another recently developed MLIP for silicon\cite{rosset2025signatures}. This potential is less accurate but computationally more efficient and reproduces the key structural, thermal, and mechanical trends obtained with the GAP potential (Supplementary Fig.~S15). Because finite-size scaling requires simulations of multiple large systems, we use this independently validated potential for the finite-size scaling analysis (Fig.~\ref{fig2}e,f).

\IfClassLoadedF{sn-jnl}{\bibliographystyle{sn-nature}}
\bibliography{ref}

\section*{Data availability}

The data that support the findings of this study are available from the corresponding author upon reasonable request.

\section*{Code availability}

All simulation setups and analysis scripts used to generate the findings of this study are available from the authors.

\section*{Acknowledgements}
We thank Prof. Yaroslav Beltukov for his help in coding the VDOS decomposition. This work was supported by the RGC grants 16307525 and C6041-24G; the National Supercomputing Center in Guangzhou, Nansha Sub-center, for providing high-performance computational resources; Taishan Scholars Program (No. tsqn202408135), Shandong Provincial NSF for Excellent Young Scholars (No. ZR2024YQ034), NSFC (Nos. 12574226 and 12274336).

\section*{Author contributions}
Z. X. and Y. H. conceived the project and designed the research. Z. X. performed the simulations and analyzed the percolation and thermomechanical properties. Z. X. and Y. H. wrote the manuscript. All authors contributed to the interpretation of the results.

\section*{Competing interests}
The authors declare no competing interests.

\end{document}


\doublespacing
\maketitle
\newpage
\setlength{\parindent}{0pt}
\setlength{\parskip}{0.1em}
\singlespacing

\section{Sample Preparation and Relaxation Process}

\begin{figure}[hb!]
\centering
\includegraphics[width=0.55\textwidth]{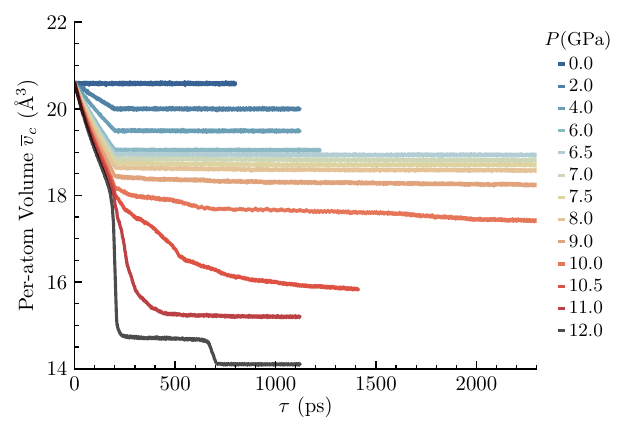}
\caption{\textbf{Relaxation at the target hydrostatic pressures.}}
\label{SM1}
\end{figure}

In addition to the simulations protocol described above, we describe the sample relaxation procedures. All samples were first annealed at 300 K under zero ambient pressure. For samples targeted at 0 GPa, an additional 800 ps relaxation was performed. For samples under finite pressures, the same initial LDA configuration was independently compressed to each target pressure over 200 ps, followed by a relaxation period of varying durations at constant pressure as shown in Fig.~\ref{SM1}. Our study focuses on the $6.5 \leq P \leq 10~\mathrm{GPa}$ range, where longer simulation times are used to ensure that the density reaches a steady state.

\begin{figure}[hb!]
\centering
\includegraphics[width=0.65\textwidth]{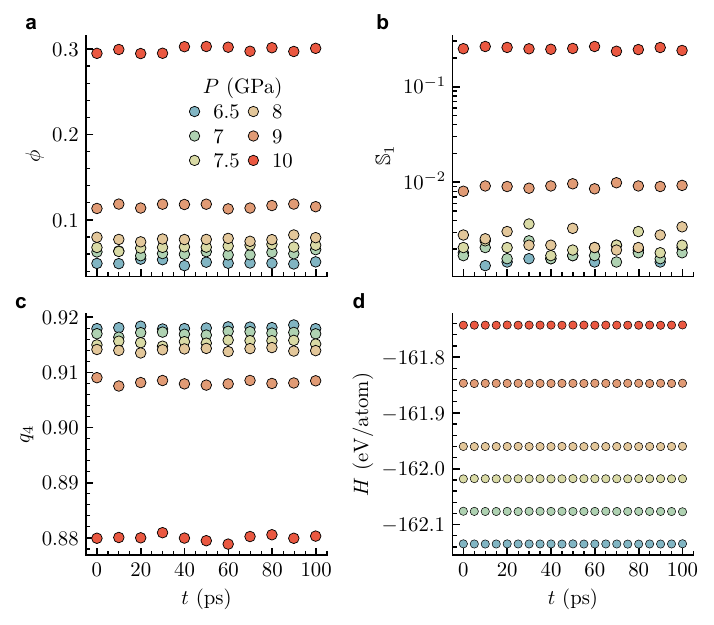}
\caption{\textbf{Stationarity of structural and energetic observables in the annealed states.} Time evolution of \textbf{a} the fraction $\phi$ of tetrahedrally disordered atoms, \textbf{b} the normalized largest-cluster size $S_1/N$, \textbf{c} the tetrahedral order parameter $q_4$, and \textbf{d} the enthalpy per atom $H$ at different pressures.}
\label{SM2}
\end{figure}

We examine the stationarity of the measured quantities. As shown in Fig.~\ref{SM2}, for the focused $6.5 \leq P \leq 10~\mathrm{GPa}$ range, $\phi$, $\mathbb{S}_1$, $q_4$, and $H$ fluctuate around time-independent values without systematic drift, confirming that these annealed states remain stable over the observation window.

\section{Structural Properties}

\subsection{Robustness against the connectivity cutoff}

\begin{figure}[hb!]
\centering
\includegraphics[width=0.82\textwidth]{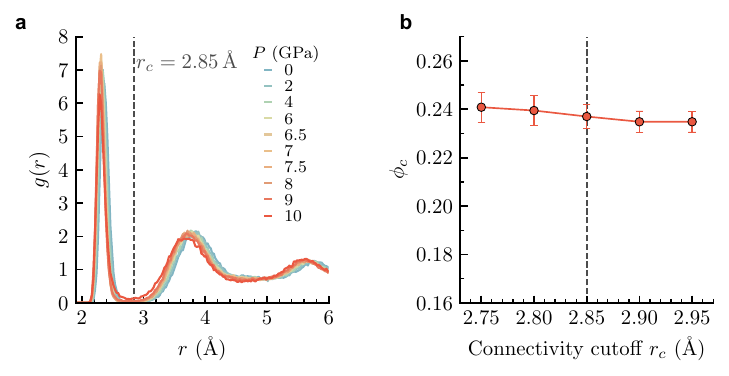}
\caption{\textbf{Robustness of the percolation threshold against the connectivity cutoff.} \textbf{a} Radial distribution function $g(r)$ at different pressures. The dashed line marks the connectivity cutoff $r_c=2.85~\text{\AA}$, located near the first minimum of $g(r)$ and separating the first coordination shell from more distant neighbors. \textbf{b} Percolation threshold $\phi_c$ obtained using different connectivity cutoffs. The dashed line indicates the value $r_c=2.85~\text{\AA}$ used throughout the main analysis. Error bars represent the uncertainty in determining $\phi_c$.}
\label{SM3}
\end{figure}

The pair distribution function is given by:

\begin{equation}\label{eqS1}
g(r)=\frac{V}{4\pi r^{2} N^2}\left\langle \sum_{i\ne j}\delta\big(r-r_{ij}\big) \right\rangle,
\end{equation}

where $r$ is the radial distance, $N$ is the total number of atoms in the simulation box of volume $V$, and $r_{ij}$ is the distance between atoms $i$ and $j$. $\delta$ denotes the Dirac delta function.

Two tetrahedrally disordered atoms are considered connected when their separation is smaller than the cutoff $r_c$. We choose $r_c=2.85~\text{\AA}$\cite{deringer2021origins,fan2024microscopic}, which lies near the first minimum of the Si--Si radial distribution function over the studied pressure range (Fig.~\ref{SM3}a) and therefore provides a natural separation between the first coordination shell and more distant neighbors. To test the sensitivity of the percolation analysis to this choice, we recalculated the critical tetrahedral disorder fraction $\phi_c$ for $r_c=2.75$--$2.95~\text{\AA}$. As shown in Fig.~\ref{SM3}b, $\phi_c$ changes only weakly, from approximately $0.24$ to $0.23$, and remains consistent within the estimated uncertainties. The identification of the percolation threshold is therefore robust against reasonable variations of the connectivity cutoff.

\subsection{Real-space structure and coordination numbers}

\begin{figure}[h!]
\centering
\includegraphics[width=0.8\textwidth]{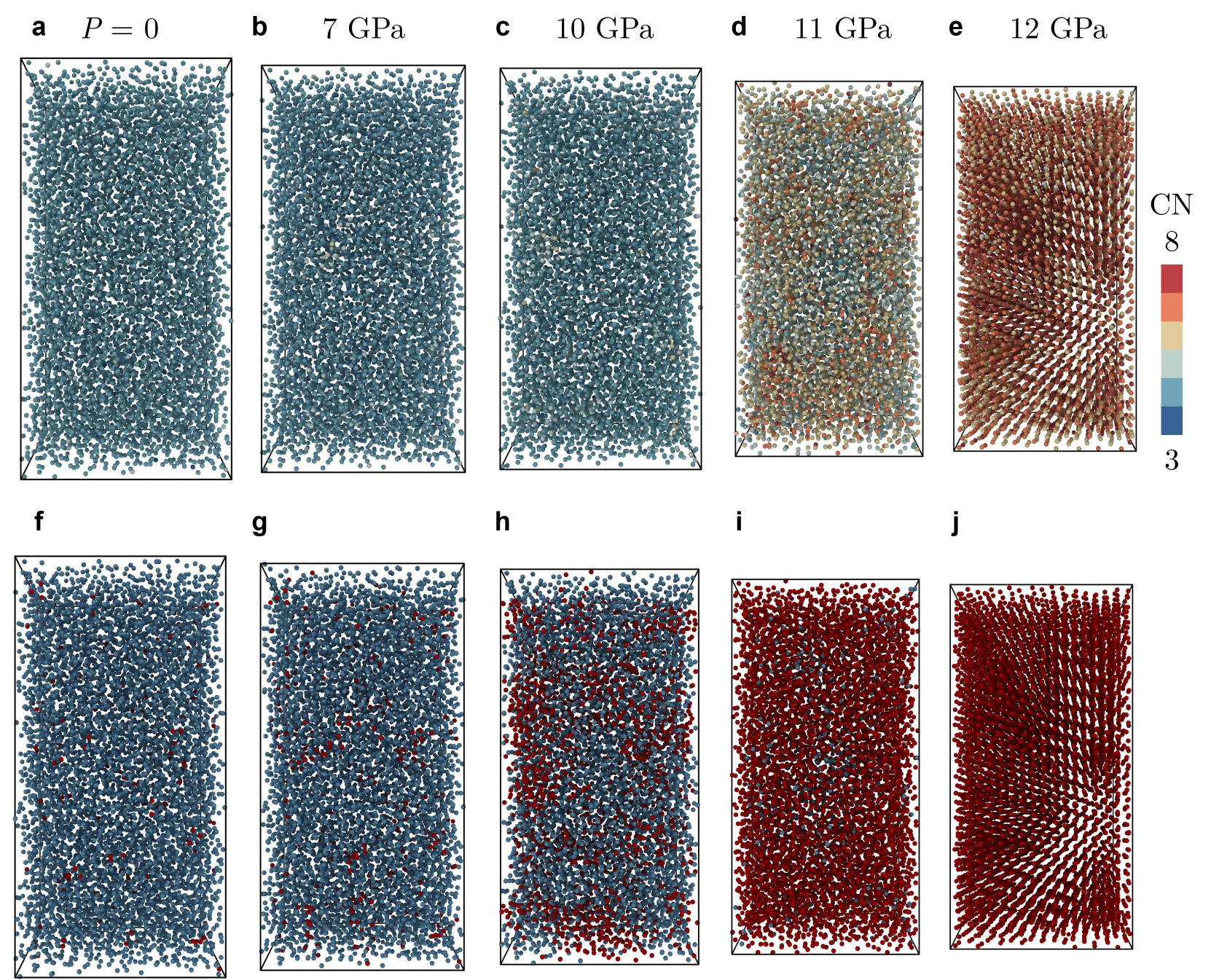}
\caption{\textbf{Snapshots of annealed a-Si states at different pressures.} \textbf{a--e} Colors represent coordination numbers; their probabilities are shown in Fig.~\ref{SM5}. \textbf{f--j} Tetrahedrally ordered and disordered atoms are colored in blue and red, respectively. Atoms are rendered as reduced-size spheres to enhance visualization of the local structure.}
\label{SM4}
\end{figure}

\begin{figure}[h!]
\centering
\includegraphics[width=0.6\textwidth]{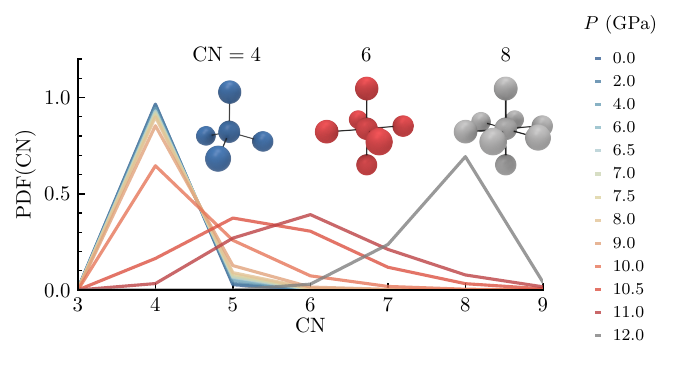}
\caption{\textbf{Probability distributions of coordination numbers of all atoms under different pressures.} The inset cartoons show the local structures of atoms with CN = 4 (tetrahedron), CN = 6 ($\beta$-Sn type), and CN = 8 (simple-hexagonal type).}
\label{SM5}
\end{figure}

Fig.~\ref{SM4} shows the spatial distribution of annealed a-Si states at different pressures. As shown in Fig.~\ref{SM4}a--c and Fig.~\ref{SM5}, for pressures below 10 GPa, nearly all Si atoms remain four-fold coordinated, consistent with predominantly local tetrahedral environments shown in Fig.~1b of the main text and in the literature, e.g. ref.\cite{fan2024microscopic}. However, the sample still maintains a disordered packing structure (Fig.~\ref{SM4}f--h). For $P > 10~{\rm GPa}$, a-Si transforms into a mixed-coordination state with four-, six-, seven-, and eightfold-coordinated atoms (Figs.~\ref{SM4}d and~\ref{SM5}), while local four-fold tetrahedral motifs are almost destroyed (Figs.~\ref{SM4}i and~\ref{SM5}). When $P = 12~{\rm GPa}$, a-Si crystallizes into a crystalline phase.

We measure the coordination-number distribution as a function of pressure, shown in Fig.~\ref{SM5}. The LDA-HDA transition at 10~GPa corresponds to a change of most atoms from four-fold to sixfold coordination, and the HDA-crystal transition at 12~GPa corresponds to a change from sixfold to eightfold (Fig.~\ref{SM5}).

\subsection{Probability distributions of local structural parameters}

\begin{figure}[hb!]
\centering
\includegraphics[width=0.7\textwidth]{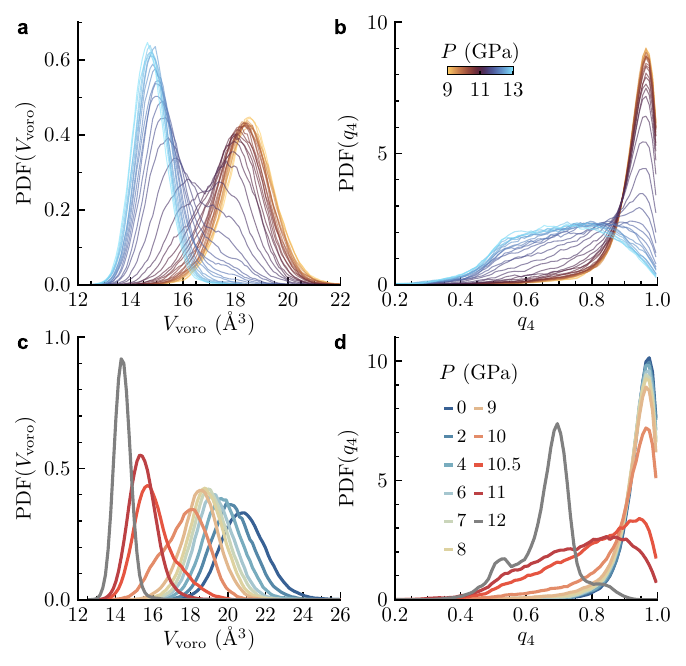}
\caption{\textbf{Evolution of the probability distribution functions of Voronoi volume $v_{\rm c}$ and tetrahedral order parameter $q_4$} during \textbf{a}, \textbf{b} the linear compression and \textbf{c}, \textbf{d} after relaxation.}
\label{SM6}
\end{figure}

Fig.~1, A and B of the main text show the average Voronoi volume $v_{\rm c}$ and tetrahedral order parameter $q_4$. Their distributions are presented in Fig.~\ref{SM6}. The peak positions of the $v_{\rm c}$ distributions under continuous compression (Fig.~\ref{SM6}a) shift between the LDA and HDA ranges, confirming earlier findings\cite{fan2024microscopic}. Notably, the distribution at each pressure exhibits a single peak, in contrast to the double-peak distribution for two-phase coexistence during a first-order transition. In addition, the shift and broadening of the $q_4$ distribution (Fig.~\ref{SM6}b) directly signal the progressive distortion of the tetrahedral network under pressure. Moreover, the results obtained for annealed states (Fig.~\ref{SM6}c,d) also demonstrate that the distributions remain unimodal throughout the LDA—HDA transition.

\subsection{Distribution of bond angles}

\begin{figure}[t!]
\centering
\includegraphics[width=\textwidth]{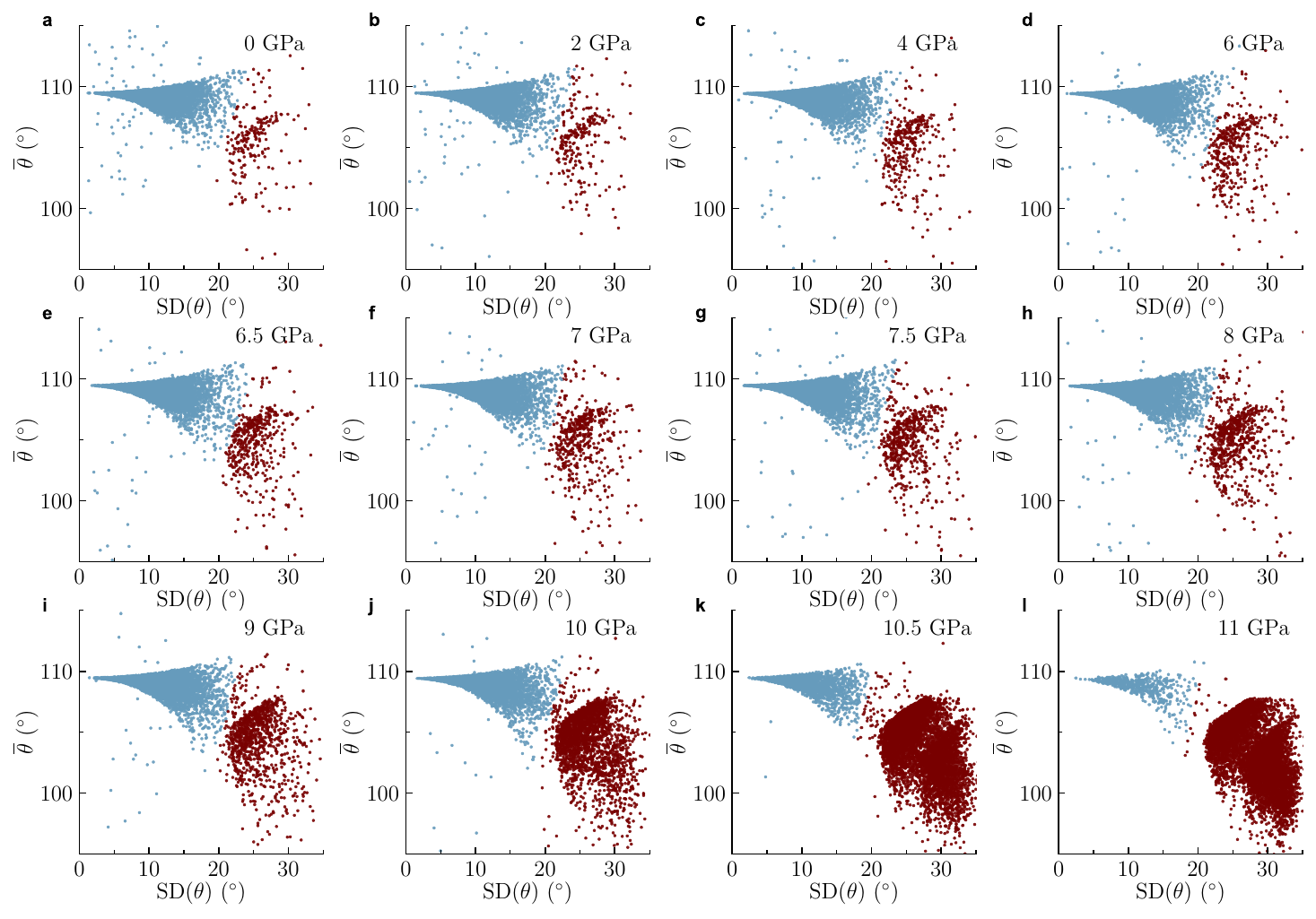}
\caption{\textbf{Bimodal clustering of atoms in the $\overline{\theta}-\rm SD(\theta)$ plane.} Each point represents an atom. $\theta=109.5^\circ$ is the perfect tetrahedral angle. The two clusters correspond to tetrahedrally ordered (blue) and disordered (red) atoms. Panels show distributions at different pressures; the 10 GPa case is Fig.~1c of the main text.}
\label{SM7}
\end{figure}

Fig.~\ref{SM7} shows the distributions of atoms in the $\overline{\theta}-\rm SD(\theta)$ parameter space across various pressures. At each pressure, the data points form two distinct clusters.

\subsection{Percolation along continuous compression}

\begin{figure}[t!]
\centering
\includegraphics[width=0.65\textwidth]{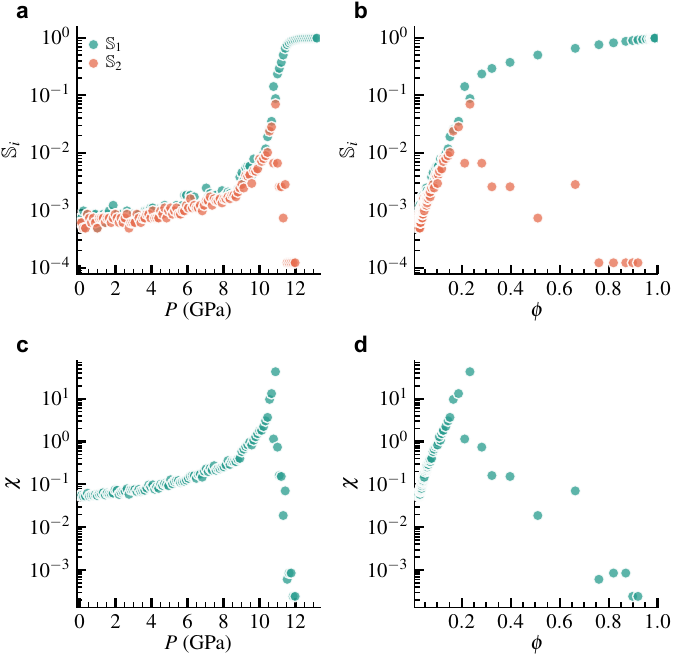}
\caption{\textbf{Percolation observables along the continuous compression pathway.} \textbf{a} Normalized sizes of the largest and second-largest clusters, $\mathbb{S}_1= S_1/N $ and $\mathbb{S}_2= S_2/N$, as functions of pressure. \textbf{b} The same quantities plotted against the fraction $\phi$. \textbf{c,d} Corresponding susceptibility $\chi$ plotted against pressure and $\phi$, respectively.}
\label{SM8}
\end{figure}

To further resolve the narrow pressure interval near the percolation threshold, we  analyzed the continuous compression pathway (the colored curve in Fig.~1a of the main text). As shown in Fig.~\ref{SM8}, the continuous simulation tracks the structural evolution in detail: $\mathbb{S}_1$ grows steadily, while $\mathbb{S}_2$ and $\chi$ peak and then decrease, as expected for a percolation transition.

Therefore, the discrete pressure steps of our annealed states do not miss any abrupt jump in these connectivity observables.

\subsection{Percolation threshold of tetrahedrally disordered atoms}

\begin{figure}[t!]
\centering
\includegraphics[width=0.65\textwidth]{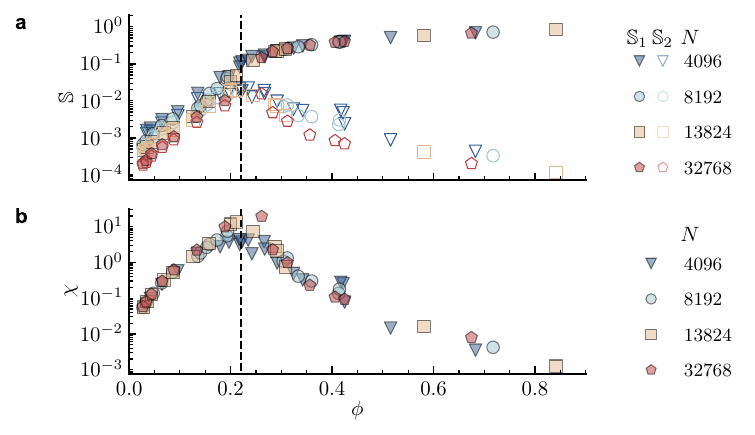}
\caption{\textbf{a} Sizes of the largest ($\mathbb{S}_1$) and second-largest ($\mathbb{S}_2$) clusters versus the tetrahedral disorder fraction $\phi$ for samples with different particle numbers $N$. \textbf{b} Susceptibility $\chi(\phi)$ for the same samples. According to percolation theory \cite{stauffer2018introduction}, the critical $\phi_c$ is identified by three concurrent signatures: the sharp rise in $\mathbb{S}_1(\phi)$, the peak in $\mathbb{S}_2(\phi)$, and the peak in $\chi(\phi)$, as indicated by the dashed vertical lines. This $\phi_c$ is used for the finite-size scaling collapse in Fig.~2e,f of the main text.}
\label{SM9}
\end{figure}

We use the fraction of tetrahedrally disordered atoms, $\phi$, as the order parameter. The peak positions of $\mathbb{S}_2(\phi)$ and $\chi(\phi)$ give the critical point $\phi_c\simeq 0.23$, which is robust across different sample sizes, as shown in Fig.~\ref{SM9}.

\subsection{Spatial correlations beyond random occupation}

\begin{figure}[t!]
\centering
\includegraphics[width=0.8\textwidth]{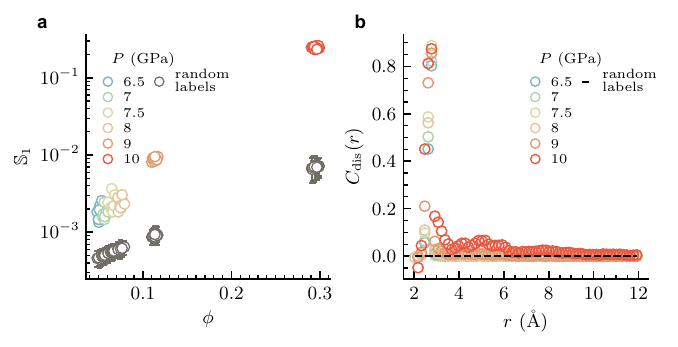}
\caption{\textbf{Spatial correlations of tetrahedrally disordered atoms compared with random occupation.} \textbf{a} Largest-cluster $\mathbb{S}_1$ as a function of the fraction $\phi$ of the tetrahedrally disordered atoms. Colored symbols show the actual configurations, while gray open symbols show the random-label control with the same atomic positions and $\phi$. \textbf{b} Spatial correlation function $C_{\rm dis}(r)$ of tetrahedrally disordered atoms at different pressures. The gray dashed curve indicates the vanishing correlation expected for random labeling.}
\label{SM10}
\end{figure}

To determine whether the cluster growth arises purely from the increasing fraction $\phi$, we performed a random-label test\cite{stauffer2018introduction}. For each configuration, we kept the atomic positions and the total number of disordered atoms unchanged, but randomly reassigned their labels. As shown in Fig.~\ref{SM10}a, at any given $\phi$, the actual distorted motifs form much larger clusters than the randomly labeled atoms. This comparison demonstrates that their connectivity is spatially correlated and is not determined by the occupation fraction alone.

We further quantify this structured arrangement using the spatial correlation function  $C_{\rm dis}(r)= \frac{\langle n_i n_j\rangle_{r_{ij}\simeq r}-\phi^2} {\phi(1-\phi)}$, where $n_i=1$ for a tetrahedrally disordered atom and $n_i=0$ otherwise, with $\langle n_i\rangle=\phi$ and $\langle\cdots\rangle_{r_{ij}\simeq r}$ denotes an average over atomic pairs separated by a distance $r$ within a radial bin. As shown in Fig.~\ref{SM10}b, the actual configurations exhibit strong positive correlations at short distances, whereas the random-label control stays near zero. These correlations decay rapidly with distance and become weak beyond a few atomic spacings, indicating that the microscopic organization is short-ranged. Thus, although the disordered motifs are locally correlated rather than randomly distributed, these correlations vanish at long distances. This short-range nature explains why  the macroscopically large-scale behavior still converges to the standard three-dimensional percolation universality class\cite{stauffer2018introduction}.

\section{Thermal and Mechanical Properties}

\subsection{Non-affine displacement}

\begin{figure}[h!]
\centering
\includegraphics[width=0.45\textwidth]{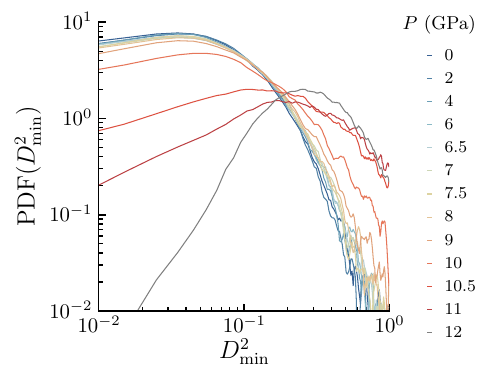}
\caption{\textbf{The probability distribution function of the non-affine displacement $D^2_{\rm min}$.}}
\label{SM11}
\end{figure}

To quantify the local deviation from an affine (uniform) deformation, we compute the non-affine squared displacement $D_{\rm min}^{2}$ using the method in ref.\cite{falk1998dynamics}. For a given central atom, let $\vec{r}_{0,i}$ and $\vec{r}_{i}$ denote the relative position vectors of its $i$-th Voronoi neighbor with respect to the central atom in the reference and current configurations, respectively. We seek a linear deformation gradient tensor $F$ that best maps the reference local environment onto the current one in a least-squares sense, i.e., minimizes

\begin{equation}
D_{\rm min}^{2}=\sum_i\left|\vec{r}_{i}-F\vec{r}_{0,i}\right|^2.
\end{equation}

The optimal deformation gradient is $F=XY^{-1}$, where

\begin{equation}
X=\sum_i\vec{r}_{i}(\vec{r}_{0,i})^T,\qquad Y=\sum_i\vec{r}_{0,i}(\vec{r}_{0,i})^T.
\end{equation}

This quantity measures the part of the local motion that cannot be described by a uniform affine transformation (i.e., the residual after removing stretching, compression, rotation, and shear).

In these annealed simulations, no external load is applied; atomic motions are driven solely by thermal fluctuations. As shown in Fig.~\ref{SM11}, the distribution of $D_{\rm min}^{2}$ shifts to larger values and broadens with increasing pressure, indicating enhanced local non-affine fluctuations and structural heterogeneity.

\begin{figure}[h!]
\centering
\includegraphics[width=\textwidth]{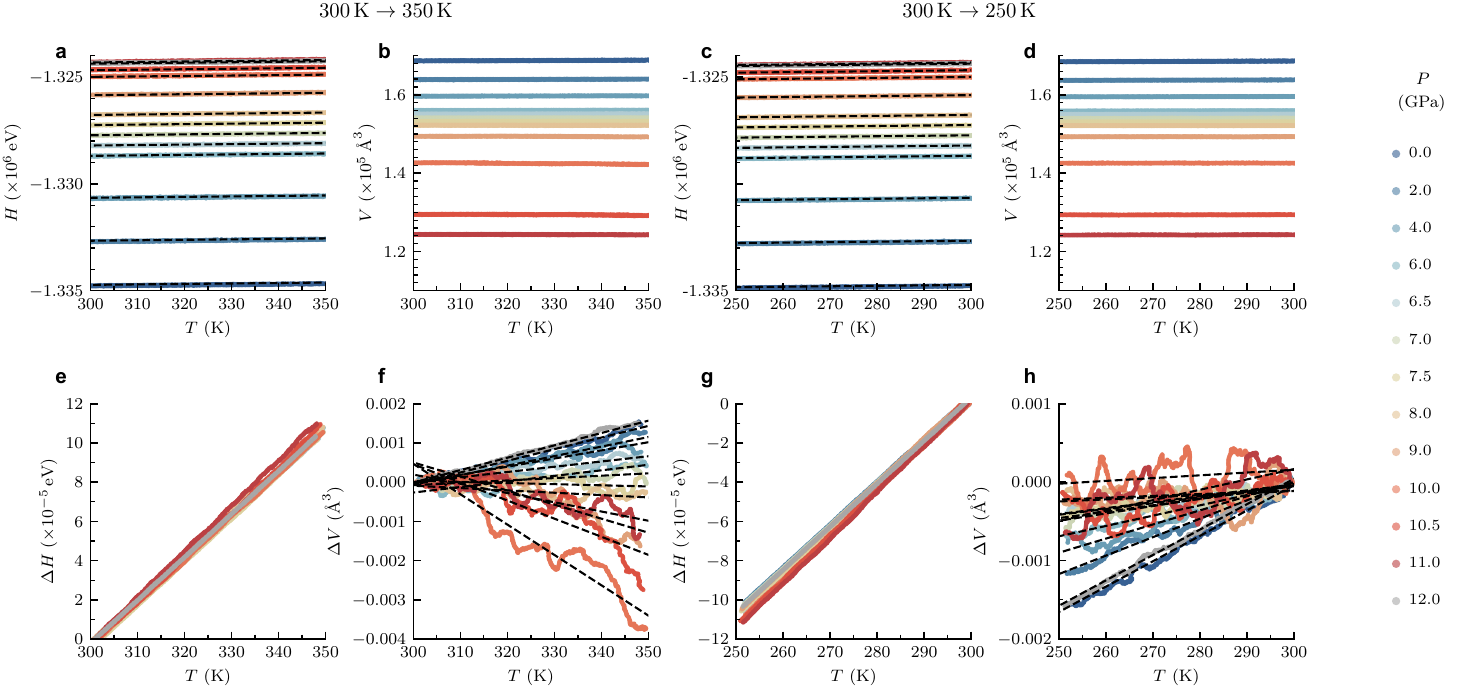}
\caption{\textbf{Temperature dependence of the enthalpy and volume of a-Si at different pressures.} \textbf{a} Enthalpy $H(T)$ and \textbf{b} volume $V(T)$ during heating from $300$ to $350~{\rm K}$. \textbf{c,d} Corresponding quantities during cooling from $300$ to $250~{\rm K}$. \textbf{e,f} Changes in enthalpy $\Delta H$ and volume $\Delta V$ relative to their values at $300~{\rm K}$ for the $300$--$350~{\rm K}$ interval. \textbf{g,h} Corresponding changes for the $250$--$300~{\rm K}$ interval. Dashed lines denote linear fits used to determine $C_p$ from $\partial H/\partial T$ and $\alpha$ from $(1/V)(\partial V/\partial T)$. The resulting values are shown in Fig.~3a,b of the main text.}
\label{SM12}
\end{figure}

\subsection{Thermal properties}

As shown in Fig.~\ref{SM12}, the thermal properties are evaluated over two temperature intervals. Starting from the annealed states at $300~{\rm K}$, we independently heat the samples from $300$ to $350~{\rm K}$ and cool them from $300$ to $250~{\rm K}$. The temperature dependences of the enthalpy $H(T)$ and volume $V(T)$ are used to determine the constant-pressure heat capacity $C_p$ and thermal expansion coefficient $\alpha$, respectively.

For each temperature interval, the changes in enthalpy and volume relative to their values at $300~{\rm K}$ are fitted linearly (Fig.~\ref{SM12}e--h). The constant-pressure heat capacity is obtained from

\begin{equation}
C_p=\frac{1}{N}\left(\frac{\partial H}{\partial T}\right)_P,
\end{equation}

where $H=E_{\rm total}+PV$ and $N$ is the number of atoms. The volumetric thermal expansion coefficient is obtained from

\begin{equation}
\alpha=\frac{1}{V}\left(\frac{\partial V}{\partial T}\right)_P.
\end{equation}

The values extracted from the $300$--$350~{\rm K}$ and $250$--$300~{\rm K}$ intervals are reported in Fig.~3a,b of the main text.

\subsection{Structural anisotropy and related quantities}

\begin{figure}[h!]
\centering
\includegraphics[width=1\textwidth]{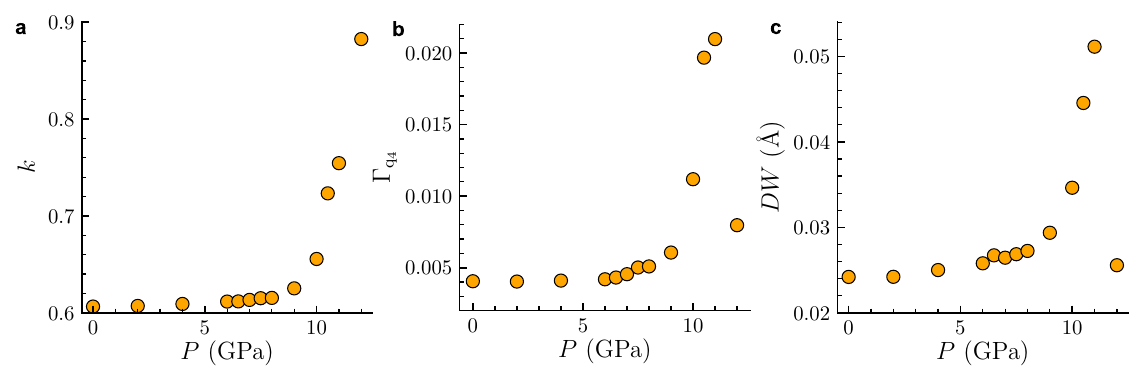}
\caption{\textbf{a} Cage anisotropy. \textbf{b} Susceptibility of the tetrahedral order parameter $q_{\rm 4}$. \textbf{c} Debye--Waller factor.}
\label{SM13}
\end{figure}

\begin{figure}[ht!]
\centering
\includegraphics[width=\textwidth]{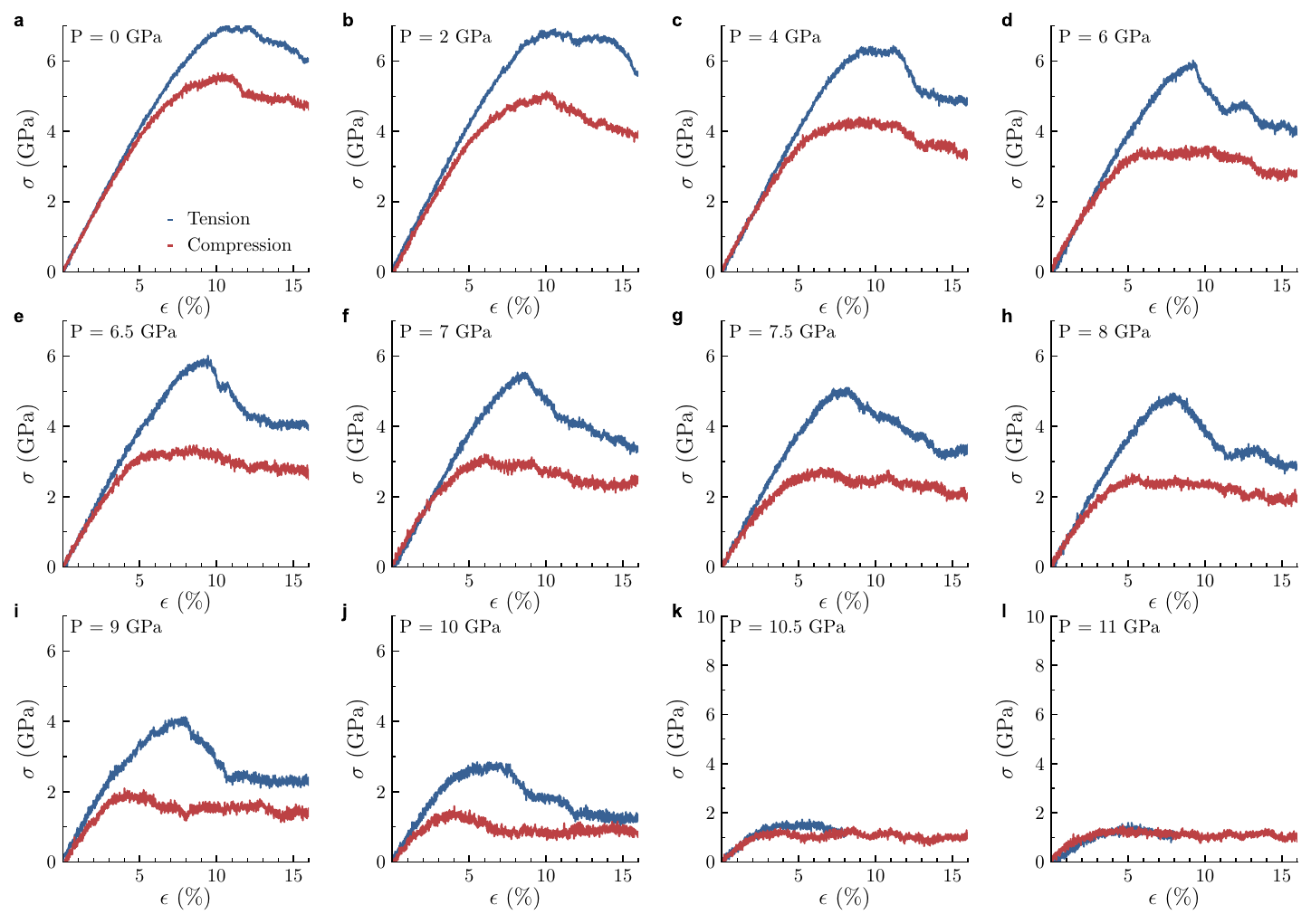}
\caption{\textbf{Stress--strain curves} under tension (blue) and compression (red) at different applied pressures, used to determine the pressure-dependent tension--compression asymmetry.}
\label{SM14}
\end{figure}

Each atom is caged by its nearest neighbors. This local cage is described by the Voronoi cell. The local structural anisotropy around each atom is quantified by calculating the shape tensor of its Voronoi cell\cite{zhang2024anisotropic}:

\begin{equation}
\bf I = \int_{\rm V}r\otimes  dr,
\end{equation}

where $V$ is the cell volume, $ r$ is the position vector relative to the cell's centroid and $\otimes$ denotes the dyadic product. We diagonalize $\bf{\rm I}$ to obtain the orthogonal eigenvectors $\bf{R_{\rm min}}$ and $\bf{R_{\rm max}}$, which reflect the semi-short and semi-long axes of the cage, respectively. The cage anisotropy parameter is then calculated by\cite{zhang2024anisotropic}:

\begin{equation}
k=|\bf{R_{\rm min}}|/|\bf{R_{\rm max}}|\in(0,1].
\end{equation}

A smaller $k$ indicates a larger anisotropy (more elongated cage). $k$ increases with $P$ (Fig.~\ref{SM13}a), indicating that the cage becomes more isotropic under pressure. As shown in Fig.~\ref{SM13}a, $k(P)$ rapidly increases at about 10~GPa, indicating that the cages become more isotropic, consistent with the higher coordination number at high pressure shown in Fig.~\ref{SM5}.

The susceptibility of the tetrahedral order parameter $q_{\rm 4}$ (Eq.~(4) of the main text) reflects its fluctuations:

\begin{equation}
\Gamma_{q_{\rm 4}} = N(\overline{q_{\rm 4}^2}-\overline{q_{\rm 4}}^2).
\end{equation}

$\Gamma_{q_{\rm 4}}$ increases with $P$ (Fig.~\ref{SM13}b), peaks at 11 GPa, and drops sharply upon crystallization, marking the HDA-crystal transition.

The Debye--Waller factor reflects the mean vibrational amplitude of atoms:

\begin{equation}
DW_{i}(t)=\sqrt{\langle[ \vec{r}_{i}(t) - \langle \vec{r}_{i}(t) \rangle]^{2} \rangle},
\end{equation}

where $\langle\vec{r}_{i}(t)\rangle$ is the average position during $[t-t_0/2,t+t_0/2]$. We set $t_0=0.004~\rm ps$. For each pressure $P$, the value reported in Fig.~\ref{SM13}c is obtained by averaging $DW_i(t)$ over all atoms and over the 4~ps trajectory after pressure annealing. Notably, the Debye--Waller factor mirrors the behavior of $\Gamma_{q_{\rm 4}}(P)$ because atomic vibrations are governed by the local structure.

\begin{figure}[ht!]
\centering
\includegraphics[width=\textwidth]{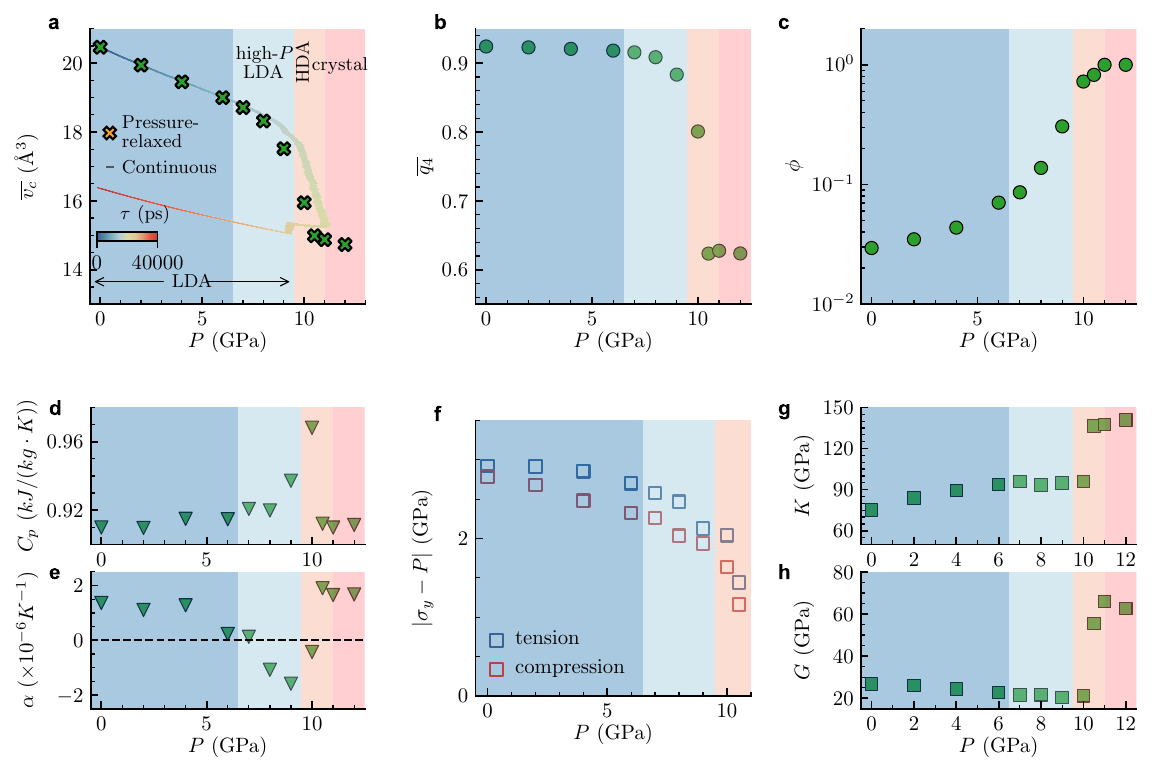}
\caption{\textbf{Properties of a-Si from an alternative MLIP potential\cite{rosset2025signatures}}; cf. GAP results in Figs.~1 and~3 of the main text. \textbf{a} Average cell volume for annealed states and continuous compression-decompression pathways (curve colored by time). \textbf{b} Average tetrahedral order parameter $\overline{q_{\rm 4}}$. \textbf{c} Fraction of tetrahedrally disordered atoms. \textbf{d} Constant-pressure heat capacity. \textbf{e} Volumetric thermal expansion coefficient. \textbf{f} Yield strengths with hydrostatic pressure removed under tension (blue) and compression (red). \textbf{g} Bulk modulus. \textbf{h} Shear modulus.}
\label{SM15}
\end{figure}

\subsection{Mechanical properties}

The yield strengths and elastic moduli in Fig.~3c--e of the main text are derived from the stress-strain curves obtained via separate MD simulations with uniaxial tension or compression (Fig.~\ref{SM14}). The simulations employed periodic boundary conditions in all three directions, with constant pressure maintained laterally ($x$- and $y$-axes). Strain was applied by deforming the sample along the $z$-axis. Engineering strain was applied up to 16\%, ensuring all samples yielded (Fig.~\ref{SM14}). The yield strength is taken as the peak stress on the stress-strain curve: $\sigma_{\rm y} = \sigma_{\rm max}(\varepsilon)$ in Fig.~\ref{SM14}.

\section{Validation with an Alternative ML Potential}

Two recent ML potentials for amorphous silicon, developed using the Gaussian Approximation Potential (GAP) framework\cite{bartok2018machine} and the machine-learning interatomic potential (MLIP) framework\cite{rosset2025signatures}, offer high accuracy for simulations under pressure. Compared to the GAP potential used in the main text, the MLIP accelerates calculations by several hundredfold with only a marginal loss in precision\cite{rosset2025signatures}. This enhanced efficiency enabled us to extend relaxation times substantially. By employing the MLIP, we extended the relaxation duration at 300~K to 20000~ps; the continuous compression and decompression pathways were similarly prolonged to 20000~ps each, i.e., 10 times longer than the corresponding GAP simulations.

The density of these long-relaxed annealed samples as a function of pressure (as illustrated in Fig.~\ref{SM15}a) is nearly identical to the results from the shorter relaxations (Fig.~1a of the main text). Other properties (Fig.~\ref{SM15}) are similar to the corresponding GAP potential results across the studied pressure range. This overall agreement demonstrates that the key properties are insensitive to the relaxation time, thereby confirming the robustness of our principal findings. All existing simulations are limited by the accessible time scale. Our relaxed states are stationary over the simulation window (Fig.~\ref{SM2}), and the key results are reproduced with a second, independent potential using tenfold longer relaxation (Fig.~\ref{SM15}), demonstrating that the reported trends are not artifacts of incomplete relaxation.

\bibliographystyle{naturemag}
\bibliography{SI-bibliography}